\documentclass[%
reprint,
 amsmath,amssymb,
 aps,
prl
]{revtex4-2}

\usepackage{graphicx}
\usepackage{dcolumn}
\usepackage{bm}
\usepackage{comment}
\usepackage{braket}
\usepackage{xcolor}

\begin{document}

\preprint{APS/123-QED}

\title{Intersite Spin-Orbit Coupling as a Topological Band Mechanism}%

\author{Adriano Di Pietro}
\email{a.dipietro@inrim.it}
\author{Vittorio Basso}%
\author{Alessandro Sola}
\affiliation{%
 Istituto Nazionale di Ricerca Metrologia (INRiM), Strada delle Cacce 91, 10135, Torino
}%
\date{\today}

\begin{abstract}
Intersite spin-orbit coupling, derived from a two-center atomic-orbital extension of the Slater-Koster formalism, acts as an independent mechanism for topological band gaps. In minimal planar models on square and triangular lattices, local SOC yields a uniform gap term, whereas intersite SOC introduces a bond-dependent term related to lattice geometry and coordination. Competing with local SOC, intersite SOC reverses the relative gap signs at inequivalent crossings at analytical thresholds, stabilizing spin-conserving phases with spin-resolved Chern numbers of magnitude two.
\end{abstract}

\maketitle

Topological insulators (TIs) represent a class of quantum materials in which an electrically insulating bulk coexists with symmetry-protected metallic boundary states~\cite{hasan_colloquium_2010,klitzing_new_1980,haldane_model_1988,kane_z_2005}. Enforced by bulk-boundary correspondence~\cite{hatsugai_chern_1993} and characterized by integer topological invariants~\cite{thouless_quantized_1982,kane_z_2005}, these one- or two-dimensional boundary channels can exhibit dissipationless transport~\cite{bernevig_quantum_2006,roth_nonlocal_2009,yan_rules_2024}. Over the past four decades, band topology has evolved from an abstract theoretical concept into one of the most active frontiers in condensed matter physics~\cite{tian_property_2017,weber_2024_2024,qi_topological_2011,breunig_opportunities_2022}. Intense research is now directed toward harnessing TIs for next-generation technologies, including low-power topological field-effect transistors that switch via electric-field-driven phase transitions~\cite{ai_transport_2026,bampoulis_quantum_2023}, magnetic-field-free spintronic devices~\cite{tokura_magnetic_2019}, and fault-tolerant quantum computation through proximity-induced superconductivity hosting Majorana or non-Abelian parafermion modes~\cite{fu_topological_2011,alicea_new_2012,mi_proposal_2013}.

Realizing these applications requires identifying and stabilizing robust topological phases with sizable bulk band gaps, a goal that has motivated extensive theoretical and computational modeling~\cite{bradlyn_topological_2017,po_symmetry-based_2017,curtarolo_high-throughput_2013}. Across first-principles workflows, Wannier-based tight-binding constructions~\cite{marzari_maximally_2012}, and low-energy effective models \cite{min_intrinsic_2006,kane_quantum_2005,konschuh_tight-binding_2010,kochan_model_2017}, a central objective is to pinpoint the microscopic Hamiltonian terms capable of driving band inversion and stabilizing nontrivial topology. While spin-orbit coupling (SOC) is universally recognized as a foundational ingredient lifting degeneracies at symmetry-protected crossings~\cite{min_intrinsic_2006,picozzi_spinorbit_2024,konschuh_tight-binding_2010}, and generating Berry curvature~\cite{berry_quantal_1984,Xiao2010}, it is equally clear that SOC alone is not sufficient~\cite{reis_bismuthene_2017}. Stabilizing a topological insulating state depends crucially on the interplay of SOC with lattice and point-group symmetries~\cite{fu_topological_2007,fu_topological_2011,bernevig_quantum_2006}, orbital hybridization and filtering~\cite{zhang_honeycomb_2014,zhang_engineering_2013}, band-inversion kinematics~\cite{bernevig_quantum_2006}, and, in some platforms, electronic correlations~\cite{stuhler_tomonagaluttinger_2020}.

Capturing this interplay in interpretable models typically requires treating SOC through a variety of effective prescriptions. Depending on the material and orbital manifold, existing approaches rely either on one-center spin-orbit coupling forms combined with multiorbital hybridization~\cite{zhang_honeycomb_2014}, quantum-well symmetry reduction~\cite{bernevig_quantum_2006}, effective spin-dependent hopping amplitudes ~\cite{kane_quantum_2005,kane_z_2005,zhang_honeycomb_2014,kato_observation_2004}. Recently, Kato and Ogata formulated a systematic microscopic framework that derives interatomic SOC matrix elements directly from atomic orbitals~\cite{kato_interatomic_2025}, effectively extending the classic Slater-Koster construction~\cite{slater_simplified_1954,sharma_general_1979} to spin-dependent hopping matrices whose form is governed by orbital character and bond geometry.

The generality of this multi-center approach to SOC - spanning arbitrary hopping directions and $s$, $p$, and $d$ orbital manifolds without ad hoc phenomenological couplings~\cite{kato_interatomic_2025} - naturally prompts an investigation into its consequences for band topology.

In this \textit{Letter}, we show that two-center intersite SOC acts as an independent microscopic mechanism for generating topological band gaps. Focusing on minimal $(p_x, p_y)$ tight-binding models on square and triangular lattices, we demonstrate that intersite SOC introduces a momentum-dependent gap component governed by the lattice structure and coordination number. This momentum dependence can invert the relative gap signs at inequivalent band crossings, driving transitions into spin-conserving topological phases with spin-resolved Chern numbers $C_\uparrow = -C_\downarrow = \pm 2$ at analytically determined critical ratios of intersite SOC to atomic SOC strengths.

\begin{figure*}
    \centering
    \includegraphics[width=0.7\linewidth]{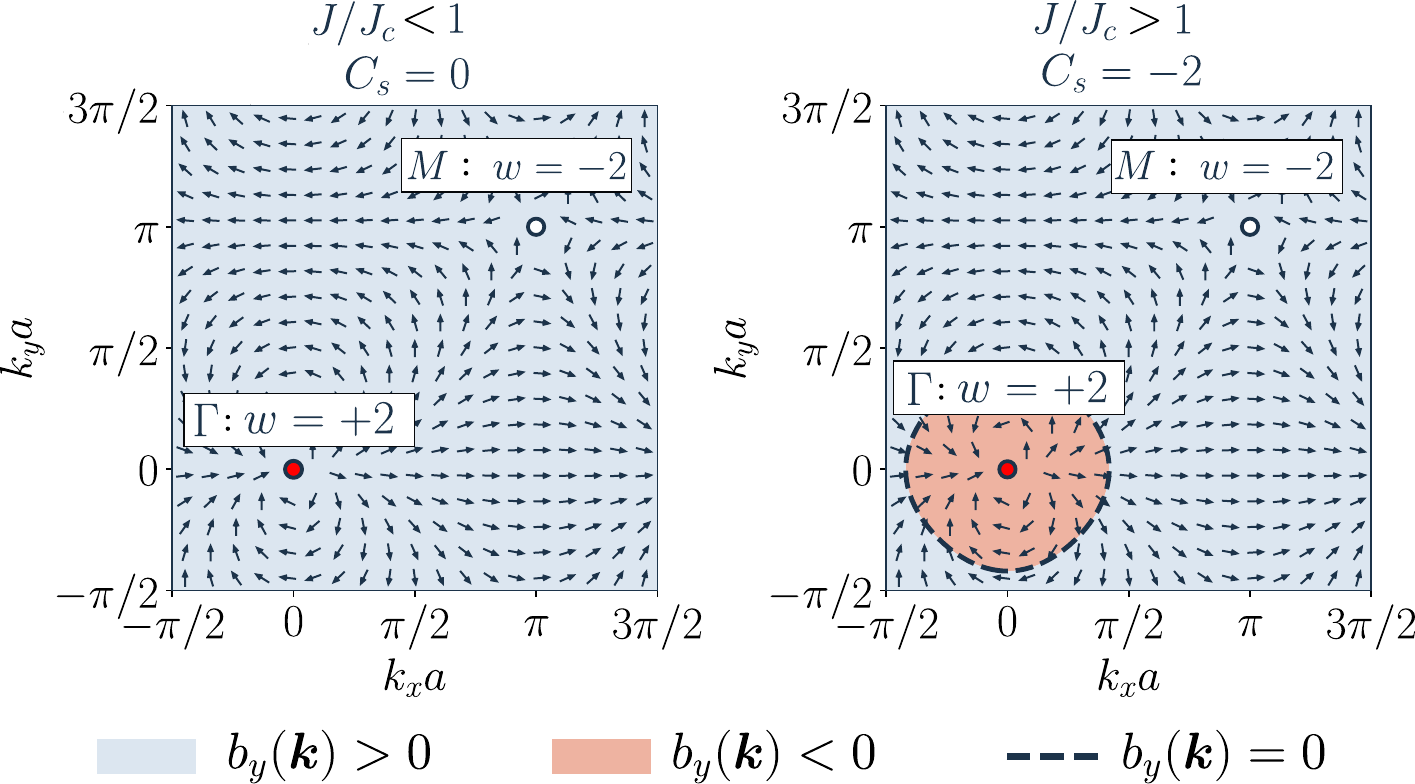}
    \caption{
Illustrative example of the topological phase transition caused by intersite SOC. i) $J<J_c$ : the $\Gamma$ and $M$ points have opposite windings $w = \pm 2$. The $b_y (\bm k)$ term has the same sign at both points. ii) $J>J_c$: the $b_y(\bm k)$ term changes sign in the vicinity of the $\Gamma$ point.
}
    \label{fig:mechanism}
\end{figure*}
\paragraph{The Hamiltonian} -- We start from a real-space tight-binding Hamiltonian containing spin-independent hopping (\(H_{\rm kin}\)), local atomic SOC (\(H_{\rm SOC}\)), and intersite SOC (\(H_{\rm iSOC}\)),
\begin{equation}
H
=
H_{\rm kin}
+
H_{\rm SOC}
+
H_{\rm iSOC}.
\label{eq:full_tb_hamiltonian}
\end{equation}
The spin-independent term is
\begin{equation}
H_{\rm kin}
=
\sum_{ij}
\sum_{\mu\mu'}
\sum_{\alpha}
t_{\mu\mu'}(\mathbf R_{ij})
c^{\dagger}_{i\mu\alpha}
c_{j\mu'\alpha},
\label{eq:hkin_real_space}
\end{equation}
where \(c^{\dagger}_{i\mu\alpha}\) creates an electron in orbital
\(\varphi_\mu\) with spin \(\alpha\) on site \(i\), and
\(\mathbf R_{ij}=\mathbf R_i-\mathbf R_j\). For \(p\)
orbitals considered here, the relevant Slater-Koster matrix elements
\cite{slater_simplified_1954} are
\begin{align}
t_{\mu\mu'}(\mathbf R)
&=
V_{pp\pi}\delta_{\mu\mu'}
+
\left(V_{pp\sigma}-V_{pp\pi}\right)
\hat R_\mu\hat R_{\mu'} ,
\label{eq:sk_hopping}
\end{align}
where \(\mu,\mu'\in\{x,y,z\}\), and the sign convention for the
\(p\)-\(p\) hopping is fixed by the orientation of \(\mathbf R\). The local atomic SOC is
\begin{equation}
H_{\rm SOC}
=
\lambda
\sum_i
\mathbf L_i\cdot\mathbf S_i .
\label{eq:local_soc_real_space_full}
\end{equation}
For the planar orbital spaces used below, we retain the \(L_zS_z\)
component \cite{konschuh_tight-binding_2010},
\begin{equation}
H_{\rm SOC}
\equiv
\lambda
\sum_i
L_{z,i}S_{z,i}.
\label{eq:local_soc_projected}
\end{equation}
In the \((p_x,p_y)\) sector, \(L_z\) is purely
off diagonal and imaginary. The intersite SOC term \cite{kato_interatomic_2025} is
\begin{equation}
H_{\rm iSOC}
=
\sum_{ij}
\sum_{\mu\mu'}
\sum_{\alpha\beta}
c^{\dagger}_{i\mu\alpha}
\left[
i\,\boldsymbol{\mathcal J}_{\mu\mu'}(\mathbf R_{ij})
\cdot
\boldsymbol{\sigma}
\right]_{\alpha\beta}
c_{j\mu'\beta},
\label{eq:hisoc_real_space}
\end{equation}
where \(\boldsymbol{\sigma}\) is the Pauli matrix vector acting in spin
space. The hopping vector is determined by the two-center overlap
integral
\begin{align}
&\boldsymbol{\mathcal J}_{\mu\mu'}(\mathbf R_{ij})
= \nonumber \\
&\frac{\hbar^2}{4m_e^2c^2}
\int d^3r\,
V(\mathbf r)
\left[
\boldsymbol{\nabla}\varphi_{\mu}(\mathbf r-\mathbf R_i)
\times
\boldsymbol{\nabla}\varphi_{\mu'}(\mathbf r-\mathbf R_j)
\right],
\label{eq:isoc_overlap}
\end{align}
where \(m_e\) is the electron mass and \(V(\mathbf r)\) is the atomic
potential. For equivalent atoms, only the symmetric two-center
contribution is present. For a reference planar bond
\(\mathbf R=R\hat{\mathbf x}\), with the two sites placed at
\(\pm\mathbf R/2\), the parameter used below is defined explicitly by
\begin{align}
J_{pp\sigma}(R)
&\equiv
\mathcal J^{\rm sym}_{xy,z}(R\hat{\mathbf x})
\nonumber\\
&=
\frac{\hbar^2}{4m^2c^2}
\int d^3r\,
V_{\mathbf R}^{\rm sym}(\mathbf r)
\left[
\boldsymbol{\nabla}\varphi_{p_x}
\!\left(\mathbf r-\frac{\mathbf R}{2}\right)
\right.
\nonumber\\[-0.2em]
&\hspace{5.2em}\left.
\times
\boldsymbol{\nabla}\varphi_{p_y}
\!\left(\mathbf r+\frac{\mathbf R}{2}\right)
\right]_z ,
\label{eq:Jpp_explicit_definition}
\end{align}
where \(V_{\mathbf R}^{\rm sym}\) is the inversion-symmetric
two-center potential. The \(p\)-\(p\) matrix elements are
\begin{equation}
\mathcal J^{\rm sym}_{\mu\mu',\tau}(\mathbf R)
=
\sum_{\nu}
\epsilon_{\mu\mu'\nu}
\left[
J_{pp\sigma}\delta_{\nu\tau}
-
\left(J_{pp\sigma}+J'_{pp\pi}\right)
\hat R_\nu\hat R_\tau
\right],
\label{eq:pp_isoc_hopping}
\end{equation}
For an in-plane bond, \(\hat R_z=0\). Within the
\((p_x,p_y)\) sector, the spin-conserving projection of
Eq.~\eqref{eq:pp_isoc_hopping} is therefore
\begin{align}
\mathcal J^{\rm sym}_{xy,z}(\mathbf R)
&=J_{pp\sigma}
-\left(J_{pp\sigma}+J'_{pp\pi}\right)\hat R_z^2
=J_{pp\sigma}, \nonumber\\
\qquad
\mathcal J^{\rm sym}_{yx,z}(\mathbf R)&=-J_{pp\sigma},
\label{eq:planar_isoc_projection}
\end{align}
The \(J'_{pp\pi}\) contribution does not appear because it is
multiplied by \(\hat R_z^2\). 

For the planar \((p_x,p_y)\) models, we denote
\(J\equiv J_{pp\sigma}\). The Hamiltonian is then block diagonal in
spin sectors \(s=\pm1\), each described by a two-band Hermitian Bloch
Hamiltonian \cite{piechon_geometric_2016},
\begin{equation}
\mathcal H_s(\mathbf k)
=
b_0(\mathbf k)\tau_0
+
\mathbf b_s(\mathbf k)\cdot\boldsymbol{\tau},
\label{eq:two_band_block}
\end{equation}
where \(\tau_0\) is the identity and
\(\boldsymbol{\tau}=(\tau_x,\tau_y,\tau_z)\) are the Pauli matrices
acting in the \((p_x,p_y)\) orbital subspace. In the analytical two-band treatment, we omit the scalar
term \(b_0(\mathbf k)\tau_0\), which does not affect the Bloch
eigenstates, Berry curvature \cite{berry_quantal_1984}, or Chern numbers \cite{hatsugai_chern_1993}. A momentum-dependent
scalar term can nevertheless modify the dispersion and close the
indirect gap.

\paragraph{Band topology as a consequence of intersite-SOC} --
We first formulate the band inversion criterion for the isolated
two-band orbital subspaces used in the \((p_x,p_y)\) models. We assume
a planar system with conserved \(S_z\).
The Hamiltonian then separates into independent spin sectors,
\begin{align}
H &= \bigoplus_{s=\pm1}\mathcal H_s(\bm k),\\
\mathcal H_s(\bm k)
&=
b_x(\bm k)\tau_x
+b_y(\bm k)\tau_y
+
b_z(\bm k)\tau_z,
\qquad s=\pm1 .
\label{eq:generic_two_band}
\end{align}
We use units in which \(\hbar=1\), so that \(S_z=s/2\), and take
\(\lambda>0\) and \(J>0\). The spin-independent terms
\(b_x(\bm k)\) and \(b_z(\bm k)\) determine the band crossings,
which occur at momenta \(\bm k_i\) satisfying
\[
b_x(\bm k_i)=b_z(\bm k_i)=0.
\]
The winding number \(w_i\) is the winding of
\([b_x(\bm k),b_z(\bm k)]\) vector along a closed loop around
\(\bm k_i\) (see Fig.\ref{fig:mechanism}).

At such a crossing, the \(\tau_y\) term anticommutes with the
spin-independent \(\tau_x\) and \(\tau_z\) terms. A nonzero
\(b_y(\bm k_i)\) therefore opens the direct gap
\(\Delta_i=2|b_y(\bm k_i)|\). In the two-band terminology introduced
above, \(b_y(\bm k_i)\) is the gap-opening mass. Its dependence on the spin is implicit through \(s\).

Local SOC and interiste SOC therefore contribute to the gap opening term
\begin{equation}
b_y(\bm k)
=
s\left[
\frac{\lambda}{2}
+
Jg(\bm k)
\right].
\label{eq:generic_mass}
\end{equation}
where the structure factor 
\begin{equation}
    g(\bm k) = (2 J s )^{-1}\,\mathrm{Tr}_{orb.}[H_{\mathrm{iSOC}}(\bm k)\cdot\tau_y]
\end{equation} and $H_{\mathrm{iSOC}}(\bm k)$ follows from the bond sum of the
intersite SOC matrix elements
\begin{equation}
    [H_{\mathrm{iSOC}}(\bm k)]_{\mu \mu^\prime \alpha\beta} = \sum_{\bm R\in N.N} e^{i \bm k \cdot \bm R} \,\,[i \bm{\mathcal{J}}_{\mu \mu^\prime} (\bm R)\cdot\bm \sigma]_{\alpha \beta} 
\end{equation}
The notation $\mathrm{Tr}_{orb.}$ implies a trace on over the orbital indices, in this case $\mu,\mu^\prime$. Since $g(\bm k)$ has no on-site Fourier
component, its Brillouin-zone integral vanishes. It can therefore
distinguish inequivalent crossings through different signs of
\(g(\bm k_i)\) (see Fig.\ref{fig:mechanism}-ii).

For isolated crossings gapped by \(b_y(\bm k_i)\neq0\), with no
additional gap closings, the spin-resolved Chern number is \cite{sticlet_geometrical_2012}

\begin{equation}
C_s
=
\frac{1}{2}
\sum_i
w_i\,
\operatorname{sgn}
\left[
b_y(\bm k_i)
\right].
\label{eq:winding_mass_criterion}
\end{equation}
This decomposition applies specifically to the two-band Hamiltonian
in Eq.~\eqref{eq:generic_two_band}
\cite{haldane_model_1988,qi_topological_2006}. A change in the sign of
\(b_y(\bm k_i)\) closes and reopens the gap at the corresponding
crossing, changing \(C_s\) by an amount fixed by \(w_i\).
Atomic SOC supplies the uniform contribution \(s\lambda/2\) to
\(b_y\), which gives \(C_s=0\) when \(b_y\) has the same sign at every
crossing because the total winding over the Brillouin zone vanishes \cite{sticlet_geometrical_2012,brown_topology_1967} (see Fig.\ref{fig:mechanism}(i)).
The momentum dependence of interiste SOC can instead reverse the sign of
\(b_y\) at a subset of crossings, producing a finite Chern number
\cite{orozco-galvan_tight-binding_2023}, as illustrated in the example of Fig.\ref{fig:mechanism}(ii).

\begin{figure}
    \centering
    \includegraphics[width=\linewidth]{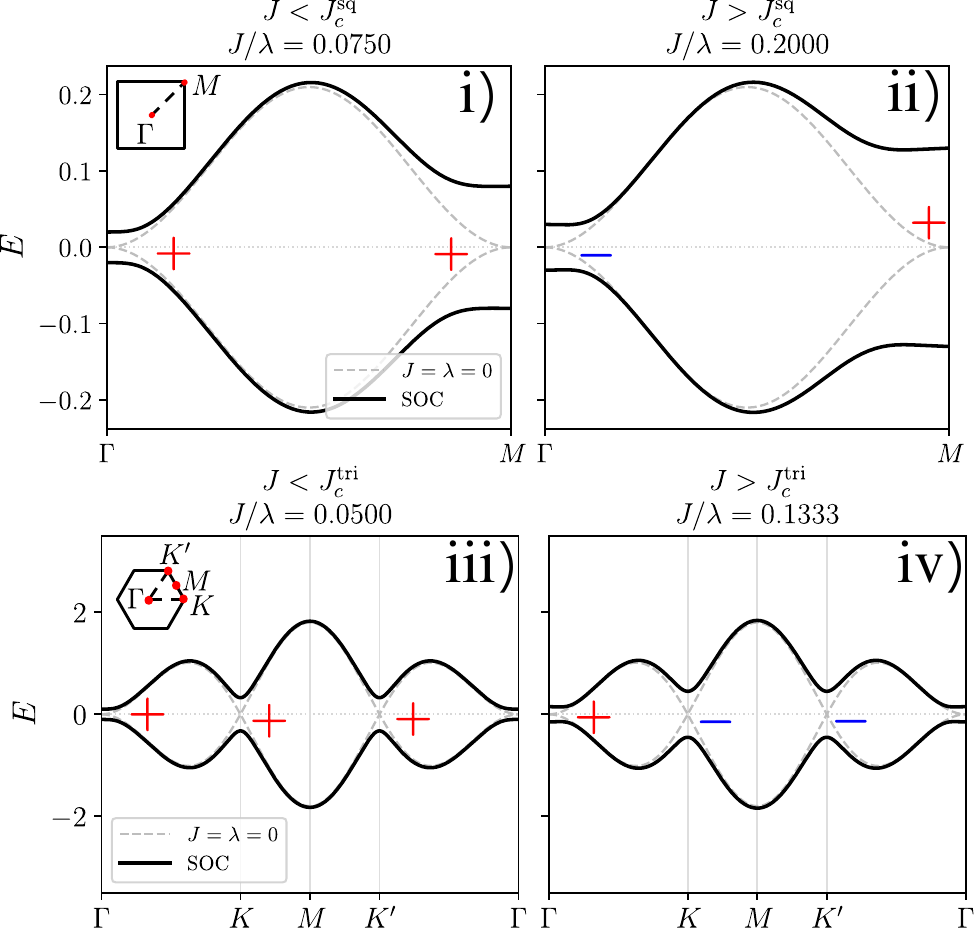}
    \caption{
    Band evolution of the square- and triangular-lattice
    \((p_x,p_y)\) models. Panels (i) and (ii) show the square-lattice
    spectrum below and above the critical coupling, while panels
    (iii) and (iv) show the corresponding triangular-lattice spectra.
    The \(+\) and \(-\) symbols indicate the mass signs at the
    spin-independent band crossings. The parameters used for the plots are 
    $A_1 = -0.7, A_2 = -0.1, \lambda = 0.1$  for the square lattice and and $A_1 = -0.9, \lambda = 0.5$ for the triangular lattice.}  
    \label{fig:square_bands}
\end{figure}

\begin{figure*}
    \centering
    \includegraphics[
        width=0.9\linewidth
    ]{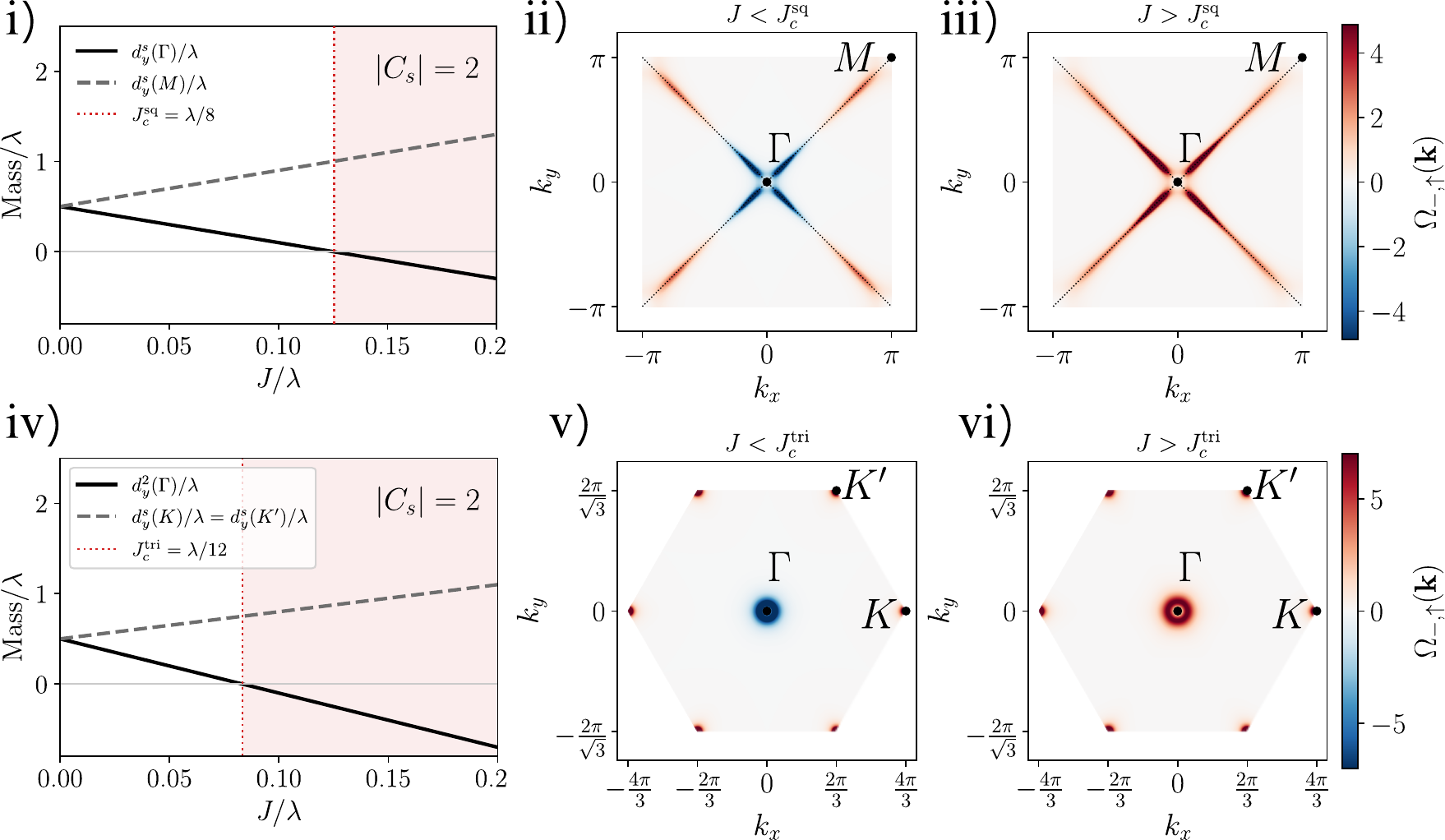}
    \caption{
    Topological transitions in the square- and triangular-lattice
    \((p_x,p_y)\) models. i) mass sign transition in the square lattice at $J_c^{\mathrm{sq}}$. The continuous line represents the gap at the $\Gamma$ point, while the dashed line represents the gap at the $M$ point.  Berry curvature plots on the square lattice for ii) $J<J_c^{\mathrm{sq}}$ and iii) $J>J_c^{\mathrm{sq}}$. iv) Mass sign transition in the triangular lattice at $J_c^{\mathrm{tri}}$. The dashed line represents the gap at the $\mathrm{K}$ and $\mathrm{K}^\prime$ points, while the continuous line represents the gap at the $\Gamma$ point.  Berry curvature plots on the square lattice for v) $J<J_c^{\mathrm{tri}}$ and vi) $J>J_c^{\mathrm{tri}}$.  For the square lattice we set the following parameters $A_1 = -0.7, A_2 = -0.04, \lambda = 0.1$, while for the triangular lattice we used $A_1 = -0.7, \lambda = 0.1$.
    }
    \label{fig:square_topology}
\end{figure*}

\paragraph{Square Lattice}
On the square lattice, NN Slater-Koster hopping is diagonal in the
$(p_x,p_y)$ basis, so that $b_x(\bm{k})=0$. The resulting degeneracies do
not form isolated crossings with nonzero winding. Hopping along the
diagonal NNN bonds generates the orbital-mixing term
$b_x(\bm{k})=2A_2\sin k_x\sin k_y$, producing isolated quadratic
crossings at $\Gamma$ and $M$. Local and intersite SOC then supply the
$\tau_y$ component that gaps these crossings. The resulting Bloch
Hamiltonian is
\begin{equation}
\mathcal{H}^{\mathrm{sq}}_{s}(\bm{k})
=
\bm{b}^{\mathrm{sq}}_{s}(\bm{k})\cdot\bm{\tau},
\end{equation}
with
\begin{equation}
\bm{b}^{\mathrm{sq}}_{s}(\bm{k})
=
\begin{pmatrix}
2A_2\sin k_x\sin k_y \\
s\left[
\dfrac{\lambda}{2}
-
2J\left(\cos k_x+\cos k_y\right)
\right] \\
-A_1\left(\cos k_x-\cos k_y\right)
\end{pmatrix}.
\label{eq:square_bloch}
\end{equation}
Here,
$A_1=V_{pp\pi}-V_{pp\sigma}$ parameterizes the NN
Slater-Koster hopping, while
$A_2=\tilde{V}_{\pi}-\tilde{V}_{\sigma}$ parameterizes the NNN
hopping (see Eq.~\eqref{eq:sk_hopping}). The parameters $\lambda$ and $J$ denote,
respectively, the local atomic SOC and the symmetric interiste SOC strength. We emphasize how in the following model we limited NNN hopping to the spin-independent hopping terms as interiste SOC hopping amplitudes are already second order compared to atomic SOC. In the absence of SOC, $J=\lambda=0$, the band structure hosts
symmetry-protected quadratic band crossing points (QBCPs)
\cite{sun_topological_2009} at
$\Gamma=(0,0)$ and $M=(\pi,\pi)$ (see Fig.~\ref{fig:square_bands}(i)). These crossings carry opposite
quadratic windings,
\begin{equation}
w_{\Gamma}=-w_M=\pm2.
\end{equation}
The SOC contribution $\propto \tau_y$ (see Eq.~\eqref{eq:square_bloch}) gaps both crossings, with masses
\begin{equation}
d^s_y(\Gamma)
=
s\left(
\frac{\lambda}{2}-4J
\right),
\qquad
b^{s}_y(M)
=
s\left(
\frac{\lambda}{2}+4J
\right).
\label{eq:square_masses}
\end{equation}
The atomic contribution has the same sign at $\Gamma$ and $M$, whereas
the interiste SOC structure factor contributes with opposite signs. A topological
transition occurs when the mass at $\Gamma$ changes sign while the mass
at $M$ remains finite (Fig.~\ref{fig:square_topology}(i)-(iii)), giving
\begin{equation}
J_{c}^{\mathrm{sq}}
=
\frac{\lambda}{8}.
\label{eq:square_threshold}
\end{equation}
For $J>J_{c}^{\mathrm{sq}}$, the two QBCPs have opposite mass signs and
Eq.~\eqref{eq:winding_mass_criterion} gives the spin-resolved Chern numbers
\cite{sheng_quantum_2006,qi_topological_2006,prodan_robustness_2009}
\begin{equation}
|C_s|=2,
\qquad
C_{\uparrow}=-C_{\downarrow}.
\label{eq:square_chern}
\end{equation}
The overall sign of $C_s$ depends on the orientation convention for the
orbital winding, while its magnitude is fixed by the quadratic charge of
the crossings (see Fig.\ref{fig:square_bands}(i)) This is also confirmed by the full Berry curvature plots (Fig.~\ref{fig:square_topology}(i)-(iii)).

\paragraph{Triangular Lattice}
In contrast, on the triangular lattice the three inequivalent NN bond
directions generate nonzero $p_x$-$p_y$ hybridization already at NN
order.  The spin-resolved Bloch vector is
\begin{equation}
\bm{b}_s^{\mathrm{tri}}(\bm{k})
=
\begin{pmatrix}
\sqrt{3}A f_x(\bm{k}) \\
s\left[
\frac{\lambda}{2}
-
2J f_m(\bm{k})
\right]\\
-A f_z(\bm{k})
\end{pmatrix},
\label{eq:tri_bloch_compact}
\end{equation}
where
\begin{align}
f_x(\bm{k})
&=
\sin\frac{k_x}{2}
\sin\frac{\sqrt{3}k_y}{2},
\\
f_m(\bm{k})
&=
\cos k_x
+
2\cos\frac{k_x}{2}
\cos\frac{\sqrt{3}k_y}{2},
\\
f_z(\bm{k})
&=
\cos k_x
-
\cos\frac{k_x}{2}
\cos\frac{\sqrt{3}k_y}{2}.
\end{align}
Here $A=V_{pp\pi}-V_{pp\sigma}$ parameterizes the NN
Slater-Koster hopping (see Eq.~\eqref{eq:sk_hopping}). In the absence of SOC ($\lambda = J = 0$), the Hamiltonian exhibits one QBCP at $\Gamma=(0,0)$ and two inequivalent Dirac crossings at (see Fig.~\ref{fig:square_bands}(iii))
\begin{equation}
K=
\left(
\frac{4\pi}{3},0
\right),
\qquad
K'=
\left(
\frac{2\pi}{3},
\frac{2\pi}{\sqrt{3}}
\right).
\end{equation}
The corresponding gap terms are
\begin{align}
b_y^{s}({\Gamma})
&=
s\left(
\frac{\lambda}{2}-6J
\right), \\
b_y^{s}({K})
&=
b_y^{s}({K^\prime})
=
s\left(
\frac{\lambda}{2}+3J
\right).
\label{eq:tri_masses}
\end{align}
The quadratic crossing carries winding number $w_{\Gamma}=-2$, while
the two Dirac points carry
$w_K=w_{K'}=+1$. Equation~\eqref{eq:winding_mass_criterion} therefore
reduces to
\begin{equation}
C_s
=
-\operatorname{sgn}
\left(
b^{s}_y(\Gamma)
\right)
+
\operatorname{sgn}
\left(b^{s}_y(K)
\right).
\label{eq:tri_chern_formula}
\end{equation}
For the $s=1$ sector and $J>0$, the gaps at $K$ and $K'$ remain positive, while the gap at $\Gamma$ changes sign at (Fig.~\ref{fig:square_bands}(iii)-(iv))
\begin{equation}
J_{c}^{\mathrm{tri}}
=
\frac{\lambda}{12}.
\label{eq:tri_threshold}
\end{equation}
Thus, for $J>J_{c}^{\mathrm{tri}}$,
\begin{equation}
|C_s|=2,
\qquad
C_{\uparrow}=-C_{\downarrow}.
\label{eq:tri_chern}
\end{equation}
As confirmed by the full Berry curvature plots (Fig.~ \ref{fig:square_topology}(iv)-(vi))

\begin{figure}
    \centering
    \includegraphics[
        width=\linewidth
    ]{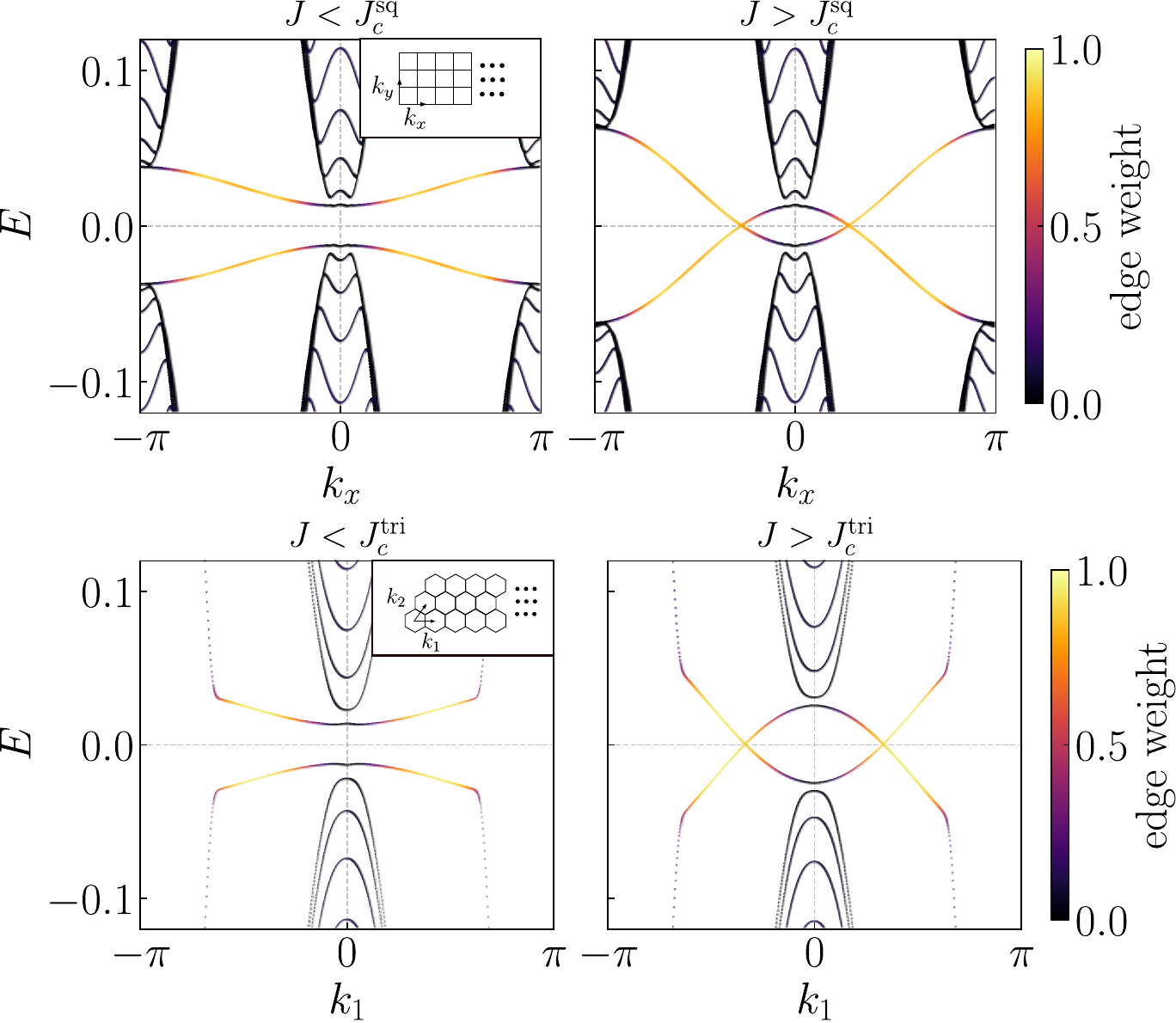}
    \caption{
    Ribbon spectra across the topological transitions for $A_1 = -0.9, \lambda = 0.05$. For the square lattice we also define $A_2 = 0.018$. The upper and lower rows
    correspond to the square and triangular lattices, respectively. For the below $J<J_c$ case, we select $J/J_c = 0.5$, while for the $J>J_c$ case we chose $J/J_c = 2$ for both the square and triangular lattice. 
    }
    \label{fig:edge_spectrum}
\end{figure}
\paragraph{Ribbon spectra and symmetry protection}

The ribbon spectra \cite{hatsugai_chern_1993,groth_kwant_2014} in Fig.~\ref{fig:edge_spectrum} provide a boundary
check of the bulk Chern numbers. Below the critical coupling, no edge
branch connects the valence and conduction bands. Above the transition,
each boundary supports two gap-traversing edge modes per spin sector,
as expected for $|C_s|=2$. The same correspondence is found for the
square and triangular lattices, despite the different crossings
involved in their respective transitions.

The presence of two edge-state pairs raises the question of their
stability when $S_z$ conservation is relaxed. Time-reversal symmetry
relates the two spin sectors and requires
\begin{equation}
C_\uparrow=-C_\downarrow,
\qquad
C_{\mathrm{tot}}=0.
\end{equation}
In the $S_z$-conserving limit, the time-reversal $\mathbb{Z}_2$ index
is $\nu=C_\uparrow\bmod 2$. Since
$C_\uparrow=-C_\downarrow=\pm2$, the phase is therefore
$\mathbb{Z}_2$-trivial, and time-reversal symmetry alone does not
protect the two helical pairs against generic spin mixing
\cite{kane_z_2005,sheng_quantum_2006,prodan_robustness_2009}. 
This classification does not affect the bulk mass-inversion mechanism
derived above. The critical couplings
$J_c^{\mathrm{sq}}=\lambda/8$ and
$J_c^{\mathrm{tri}}=\lambda/12$ satisfy $J_c<\lambda$, showing that the
coherent contribution of several bonds can invert the masses even when
the microscopic interiste SOC amplitude is smaller than the atomic-SOC
strength. The behavior under general spin-mixing perturbations lies
outside the scope of the present spin-conserving models.

\paragraph{Conclusion}

In summary, we have shown that two-center intersite spin-orbit coupling, derived from an extension of the Slater-Koster formalism~\cite{kato_interatomic_2025}, acts as an independent mechanism for stabilizing topological band gaps. In the minimal $(p_x, p_y)$ tight-binding models studied here, spin-independent Slater-Koster hybridization~\cite{slater_simplified_1954} produces band crossings carrying nonzero orbital winding. While both local atomic SOC ($\lambda$) and intersite SOC ($J$) contribute to the same gap-opening term, they enter with different momentum dependence: local atomic SOC supplies a uniform contribution, whereas intersite SOC is governed by the lattice geometry and coordination, making the reversal of the relative gap signs at inequivalent crossings possible. On square and triangular lattices, this competition drives topological phase transitions at analytically determined critical couplings, $J_c^{\mathrm{sq}} = \lambda/8$ and $J_c^{\mathrm{tri}} = \lambda/12$, stabilizing spin-conserving phases with spin-resolved Chern numbers $C_\uparrow = -C_\downarrow = \pm 2$.
The $(p_x,p_y)$ model provides a setting in which this mechanism can be analyzed explicitly. More broadly, establishing intersite SOC as an independent driver of band inversion opens an alternative route to topological insulating phases. This perspective motivates a systematic classification of the orbital manifolds and crystal structures that maximize intersite SOC-driven band inversion, and encourages the exploration of potentially lighter-element or structurally tunable material platforms for realizing topological quantum devices.

\paragraph{Acknowledgments-}
This project has been funded by the Italian Ministry of University and Research (MUR) in the framework of the continuing-nature project ”NextGeneration Metrology” and the Research Projects of Relevant National Interest (PRIN project Xverse T. E. C“Transverse thermoelectric energy conversion”: Grant No. 2022LLWM5F).

\bibliographystyle{apsrev4-2}

%

\end{document}


\title{Supplemental Material for\\
``Intersite Spin-Orbit Coupling as a Topological Band Mechanism''}

\author{Adriano Di Pietro}
\email{a.dipietro@inrim.it}
\author{Vittorio Basso}
\author{Alessandro Sola}
\affiliation{Istituto Nazionale di Ricerca Metrologica (INRiM),
Strada delle Cacce 91, 10135 Torino, Italy}

\date{\today}
\maketitle

\section{Projected lattice Hamiltonians}
\label{sec:supp_lattice_hamiltonians}

\begin{figure}
    \centering
    \includegraphics[width=0.6\textwidth]{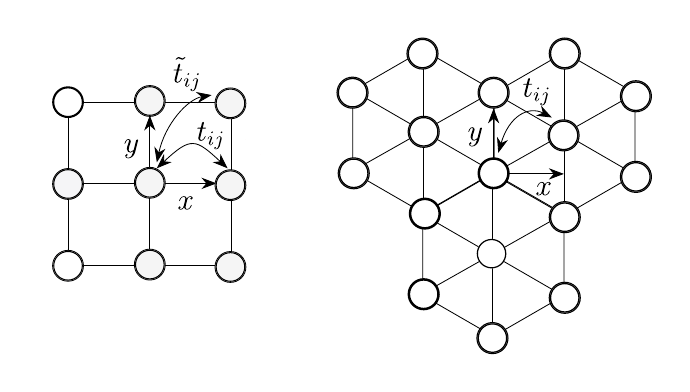}
    \caption{Schematic representation of the square and triangular lattices. Left panel) square lattice with nearest neighbor (NN) and next nearest neighbor (NNN) lattice sites. $t_{ij}$ and $\tilde{t}_{ij}$ represent the NN and NNN hopping mechanism, respectively. Right panel) triangular lattice with displayed NN and NNNs. $t_{ij}$ represents the NN hopping mechanism.}
    \label{fig:placeholder}
\end{figure}

We start by recalling the form of the spin independent (kinetic) component of the Hamiltonian as defined in the main text
\begin{equation}
H_{\rm kin}
=
\sum_{ij}
\sum_{\mu\mu'}
\sum_{\alpha}
t_{\mu\mu'}(\mathbf R_{ij})
c^{\dagger}_{i\mu\alpha}
c_{j\mu'\alpha},
\label{eq:hkin_real_space}
\end{equation}
where \(c^{\dagger}_{i\mu\alpha}\) creates an electron in orbital
\(\varphi_\mu\) with spin \(\alpha\) on site \(i\), and
\(\mathbf R_{ij}=\mathbf R_i-\mathbf R_j\).
We set the lattice constant to unity, labeling nearest neighbors via the notation $\hat{\bm{R}}_n$ 
For a bond direction
\(\hat{\boldsymbol R}=(\hat R_x,\hat R_y)\), the
spin-independent Slater-Koster matrix in the
\((p_x,p_y)\) basis is
\begin{equation}
t(\hat{\boldsymbol R})
=
V_{pp\pi}\tau_0
+(V_{pp\sigma}-V_{pp\pi})
\begin{pmatrix}
\hat R_x^2&\hat R_x\hat R_y\\
\hat R_x\hat R_y&\hat R_y^2
\end{pmatrix}.
\label{eq:supp_sk_bond_matrix}
\end{equation}
We use the standard Fourier transform convention of creation/annihilation electron operators
\begin{equation}
c_{i\mu s}
=
\frac{1}{\sqrt N}
\sum_{\mathbf k}
e^{\ii\mathbf k\cdot\mathbf R_i}
c_{\mathbf k\mu s}.
\label{eq:supp_fourier_convention}
\end{equation}
Choosing one vector \(\boldsymbol R_n\) from each pair of opposite
bonds, the Bloch sum is
\begin{equation}
H_{\mathrm{orb}}(\mathbf k)
=
\sum_n
\left[
t(\hat{\boldsymbol R}_n)
e^{\ii\mathbf k\cdot\boldsymbol R_n}
+t^{\dagger}(\hat{\boldsymbol R}_n)
e^{-\ii\mathbf k\cdot\boldsymbol R_n}
\right]
=
2\sum_n
t(\hat{\boldsymbol R}_n)
\cos(\mathbf k\cdot\boldsymbol R_n).
\label{eq:supp_general_bond_sum}
\end{equation}
The last equality follows because the spin-independent bond matrices are
real and symmetric.

In the spin-conserving \(\{p_x,p_y\}\) subspace, the scalar dispersion
proportional to \(\tau_0\) does not affect the eigenvectors and will be
omitted. Each spin sector is then described by
\begin{equation}
H_s(\mathbf k)=\vect{b}_s(\mathbf k)\cdot\vect{\tau},
\qquad s=\pm1,
\label{eq:supp_two_band_general}
\end{equation}
where \(\vect{\tau}\) acts in orbital space. The projected atomic SOC is
\(s\lambda\tau_y/2\), because all linear combinations of $p_x$ and $p_y$ can only yield an orbital momentum contribution $\propto L_z$. Consequently, local SOC can only contribute a fixed component to $b_y^s$ for all the considered lattices
\begin{equation}
b_y^s
=s\frac{\lambda}{2}.
\label{eq:supp_general_mass}
\end{equation}

\subsection{Square lattice}
\label{subsec:supp_square}

For the square lattice we define, as in the Letter,
\begin{equation}
A_1=V_{pp\pi}-V_{pp\sigma},
\qquad
A_2=\widetilde V_{\pi}-\widetilde V_{\sigma}.
\label{eq:supp_square_A_definitions}
\end{equation}
The two independent nearest-neighbor vectors are
\begin{equation}
\boldsymbol R_1=(1,0),
\qquad
\boldsymbol R_2=(0,1).
\label{eq:supp_square_nn_vectors}
\end{equation}
Their bond matrices are
\begin{equation}
t(\boldsymbol R_1)=
\begin{pmatrix}
V_{pp\sigma}&0\\
0&V_{pp\pi}
\end{pmatrix},
\qquad
t(\boldsymbol R_2)=
\begin{pmatrix}
V_{pp\pi}&0\\
0&V_{pp\sigma}
\end{pmatrix}.
\label{eq:supp_square_nn_matrices}
\end{equation}
Equation~\eqref{eq:supp_general_bond_sum} then gives
\begin{align}
H_{\mathrm{orb}}^{\mathrm{NN}}(\mathbf k)
&=
2t(\boldsymbol R_1)\cos k_x+2t(\boldsymbol R_2)\cos k_y
\nonumber\\
&=
\epsilon_{\mathrm{NN}}(\mathbf k)\tau_0
-A_1(\cos k_x-\cos k_y)\tau_z,
\label{eq:supp_square_nn_sum}\\
\epsilon_{\mathrm{NN}}(\mathbf k)
&=
(V_{pp\sigma}+V_{pp\pi})(\cos k_x+\cos k_y).
\label{eq:supp_square_nn_scalar}
\end{align}

The orbital-mixing term comes from the two independent
next-nearest-neighbor vectors
\begin{equation}
\tilde{\boldsymbol {R}}_1=(1,1),
\qquad
\tilde{\boldsymbol {R}}_2=(1,-1).
\label{eq:supp_square_nnn_vectors}
\end{equation}
Writing the NNN Slater-Koster amplitudes as
\(\widetilde V_{\sigma},\widetilde V_{\pi}\), their bond matrices are
\begin{equation}
\widetilde t_{\pm}
=
\widetilde V_{\pi}\tau_0
+\frac{\widetilde V_{\sigma}-\widetilde V_{\pi}}{2}
\begin{pmatrix}
1&\pm1\\
\pm1&1
\end{pmatrix}.
\label{eq:supp_square_nnn_matrices}
\end{equation}
Their sum reduces to
\begin{align}
H_{\mathrm{orb}}^{\mathrm{NNN}}(\mathbf k)
&=
2\widetilde t_+\cos(k_x+k_y)
+2\widetilde t_-\cos(k_x-k_y)
\nonumber\\
&=
\epsilon_{\mathrm{NNN}}(\mathbf k)\tau_0
+2A_2\sin k_x\sin k_y\,\tau_x,
\label{eq:supp_square_nnn_sum}\\
\epsilon_{\mathrm{NNN}}(\mathbf k)
&=
2(\widetilde V_{\sigma}+\widetilde V_{\pi})
\cos k_x\cos k_y.
\label{eq:supp_square_nnn_scalar}
\end{align}
After discarding the two scalar dispersions and adding the
local SOC, the Bloch vector is
\begin{equation}
\vect{b}^{\mathrm{sq}}_s(\mathbf k)
=
\begin{pmatrix}
2A_2\sin k_x\sin k_y\\[2pt]
s\dfrac{\lambda}{2}\\[4pt]
-A_1(\cos k_x-\cos k_y)
\end{pmatrix}.
\label{eq:supp_square_bloch_vector}
\end{equation}
The spin-independent model has quadratic crossings at
\(\Gamma=(0,0)\) and \(M=(\pi,\pi)\), with opposite windings of
magnitude two.

\subsection{Triangular lattice}
\label{subsec:supp_triangular}

We choose the three independent nearest-neighbor vectors
\begin{equation}
\boldsymbol R_1=(1,0),
\qquad
\boldsymbol R_2=\left(\frac12,\frac{\sqrt3}{2}\right),
\qquad
\boldsymbol R_3=\left(-\frac12,\frac{\sqrt3}{2}\right),
\label{eq:supp_triangular_nn_vectors}
\end{equation}
and include their opposites through Hermitian conjugation. For simplicity, we define
\begin{equation}
q_1=k_x,
\qquad
q_2=\frac{k_x}{2}+\frac{\sqrt3k_y}{2},
\qquad
q_3=-\frac{k_x}{2}+\frac{\sqrt3k_y}{2}.
\label{eq:supp_triangular_bond_phases}
\end{equation}
and
\begin{align}
f_x(\mathbf k)
&=
\sin\left(\frac{k_x}{2}\right)
\sin\left(\frac{\sqrt3 k_y}{2}\right),
\label{eq:supp_fx}\\
f_m(\mathbf k)
&=
\cos k_x
+2\cos\left(\frac{k_x}{2}\right)
\cos\left(\frac{\sqrt3 k_y}{2}\right),
\label{eq:supp_fm}\\
f_z(\mathbf k)
&=
\cos k_x
-\cos\left(\frac{k_x}{2}\right)
\cos\left(\frac{\sqrt3 k_y}{2}\right).
\label{eq:supp_fz}
\end{align}
\(t(\hat{\boldsymbol\delta}_n)\) represents the hopping matrix as defined by Slater and Koster (\cref{eq:supp_sk_bond_matrix}). With
\(A=V_{pp\pi}-V_{pp\sigma}\), the NN sum decomposes as
\begin{equation}
H_{\mathrm{orb}}^{\mathrm{tri}}(\mathbf k)
=
2\sum_{n=1}^{3} t(\hat{\bm R}_n) \cos q_n
=
\epsilon_0^{\mathrm{tri}}(\mathbf k)\tau_0
+b_x^{\mathrm{tri}}(\mathbf k)\tau_x
+b_z^{\mathrm{tri}}(\mathbf k)\tau_z,
\label{eq:supp_triangular_nn_sum}
\end{equation}
where
\begin{align}
\epsilon_0^{\mathrm{tri}}(\mathbf k)
&=
(V_{pp\sigma}+V_{pp\pi})f_m(\mathbf k),
\label{eq:supp_triangular_scalar}\\
b_x^{\mathrm{tri}}(\mathbf k)
&=
2\sum_{n=1}^{3}[t(\hat{\bm R}_n)]_{xy}\cos q_n
=\sqrt3 A f_x(\mathbf k),
\label{eq:supp_triangular_dx_sum}\\
b_z^{\mathrm{tri}}(\mathbf k)
&=
\sum_{n=1}^{3}\left\lbrace[t(\hat{\bm R}_n)]_{xx}-[t(\hat{\bm R}_n)]_{yy}\right\rbrace\cos q_n
=-Af_z(\mathbf k).
\label{eq:supp_triangular_dz_sum}
\end{align}
Dropping the scalar term and adding local SOC gives
\begin{equation}
\vect{b}^{\mathrm{tri}}_s(\mathbf k)
=
\begin{pmatrix}
\sqrt3 A f_x(\mathbf k)\\[2pt]
s\dfrac{\lambda}{2}\\[4pt]
-Af_z(\mathbf k)
\end{pmatrix}.
\label{eq:supp_triangular_bloch_vector}
\end{equation}
The spin-independent crossings consist of a quadratic crossing at
\(\Gamma=(0,0)\) and two Dirac crossings at
\begin{equation}
K=\left(\frac{4\pi}{3},0\right),
\qquad
K'=\left(\frac{2\pi}{3},\frac{2\pi}{\sqrt3}\right).
\label{eq:supp_triangular_high_symmetry_points}
\end{equation}

\section{Two-center intersite SOC}
\label{sec:supp_two_center}
In the following we provide a brief derivation of the intersite SOC contribution to the triangular and square lattices presented in the main text. We start by writing out the full microscopic intersite spin-orbit coupling (iSOC) Hamiltonian as
\begin{equation}
H_{\mathrm{iSOC}}
=
\sum_{ij}\sum_{\mu\mu'}\sum_{\alpha\beta}
c_{i\mu\alpha}^{\dagger}
\left[
\ii\,\vect{\mathcal J}^{\mu\mu'}(\mathbf R_{ij})\cdot\vect{\sigma}
\right]_{\alpha\beta}
c_{j\mu'\beta},
\label{eq:supp_isoc_real_space}
\end{equation}
where \(\vect{\sigma}\) acts in spin space and
\begin{equation}
\vect{\mathcal J}^{\mu\mu'}(\mathbf R_{ij})
=
\frac{\hbar^2}{4m^2c^2}
\int d^3r\,V(\mathbf r)
\left[
\nabla\phi_{\mu}(\mathbf r-\mathbf R_i)
\times
\nabla\phi_{\mu'}(\mathbf r-\mathbf R_j)
\right].
\label{eq:supp_isoc_integral}
\end{equation}
Within the two-center approximation of Ref.~\cite{kato_interatomic_2025},
the symmetric \(p\)-orbital contribution on a bond
\(\hat{\mathbf \delta}\) is
\begin{equation}
\mathcal J^{\mathrm{sym}}_{\mu\mu',\tau}(\hat{\mathbf R})
=
\sum_{\nu}\epsilon_{\mu\mu'\nu}
\left[
J_{pp\sigma}\delta_{\nu\tau}
-
\left(J_{pp\sigma}+J'_{pp\pi}\right)
\hat R_{\nu}\hat R_{\tau}
\right].
\label{eq:supp_isoc_two_center}
\end{equation}
For a planar bond, \(\hat R_z=0\). Restricting to a
\(\{p_x,p_y\}\) subspace, we immediately observe we have only to non vanishing entries ($\mathcal J^{\mathrm{sym}}_{xy,z}$ and $\mathcal J^{\mathrm{sym}}_{yx,z} $) that couple to the spin eigenstate
\(\sigma_z\lvert s\rangle=s\lvert s\rangle\), with \(s=\pm1\). We therefore have
\begin{equation}
\mathcal J^{\mathrm{sym}}_{xy,z}=J_{pp\sigma},
\qquad
\mathcal J^{\mathrm{sym}}_{yx,z}=-J_{pp\sigma},
\label{eq:supp_planar_elements}
\end{equation}
allowing us to use the shorthand  convention
\begin{equation}
J\equiv J_{pp\sigma}.
\label{eq:supp_J_definition}
\end{equation}
In each spin $s$ subspace, the iSOC contribution can be expressed as 
\begin{equation}
\ii sJ
\begin{pmatrix}
0&1\\
-1&0
\end{pmatrix}
=-sJ\tau_y.
\label{eq:supp_planar_bond_matrix}
\end{equation}
in the \(\{p_x,p_y\}\) orbital basis.
The full intersite SOC contribution to the tight binding Hamiltonian can be obtained by performing the bond sum as with the normal kinetic terms. For each spin subspace $s$ we can write

\begin{align}
H_{\mathrm{iSOC},s}(\mathbf k)
&=-s J\sum_n \exp(i \bm k\cdot \bm R_n) \tau_y \\
&=s J g(\bm k) \tau_y
\label{eq:supp_general_isoc_mass}
\end{align}
where $\bm R_n$ label the considered NNs and \(g(\mathbf k) := \sum_n \exp(i \bm k\cdot \bm R_n)\)  is the 
structure factor. In the conventions of the Letter,for the square and triangular lattice we obtain, respectively
\begin{equation}
g_{\mathrm{sq}}(\mathbf k)
=-2(\cos k_x+\cos k_y),
\qquad
g_{\mathrm{tri}}(\mathbf k)
= -2 \bigg[\cos k_x
+
2\cos\frac{k_x}{2}
\cos\frac{\sqrt{3}k_y}{2}\bigg].
\label{eq:supp_structure_factors}
\end{equation}
Adding the intersite SOC contribution to the Bloch vectors of Eqs.\eqref{eq:supp_square_bloch_vector} and \eqref{eq:supp_triangular_bloch_vector} we have the full expressions portrayed in the main text, namely
\begin{equation}
\bm{d}^{\mathrm{sq}}_{s}(\bm{k})
=
\begin{pmatrix}
2A_2\sin k_x\sin k_y \\
s\left[
\dfrac{\lambda}{2}
-
2J\left(\cos k_x+\cos k_y\right)
\right] \\
-A_1\left(\cos k_x-\cos k_y\right)
\end{pmatrix} \quad \quad 
\bm{d}_s^{\mathrm{tri}}(\bm{k})
=
\begin{pmatrix}
\sqrt{3}A f_x(\bm{k}) \\
s\left[
\frac{\lambda}{2}
-
2J f_m(\bm{k})
\right]\\
-A f_z(\bm{k})
\end{pmatrix} .
\end{equation}

\section{Edge Spectra}
\label{sec:Edge_Spectra}
\begin{figure}
    \centering
    \includegraphics[width=0.4\textwidth]{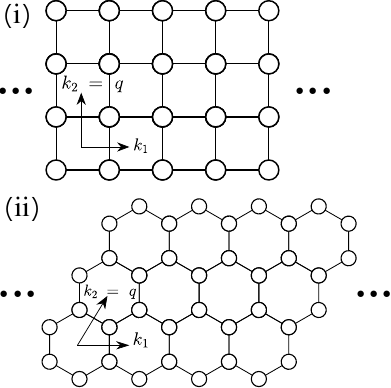}
    \caption{Schematic representation of the square (i) and triangular lattices in ribbon form (ii). In both cases we represent $k_1$ as the conserved momentum component and $k_2 = q$ as the $k$ direction along which we truncate the bulk material in reals space.}
    \label{fig:placeholder}
\end{figure}

For each spin sector $s=\pm1$, we construct a ribbon from the
$(p_x,p_y)$ Hamiltonian of Eq.~(S37) \cite{hatsugai_chern_1993,groth_kwant_2014}, with the scalar dispersion omitted
as in Eq.~(S5). We write the lattice sites as
$\mathbf R_{\ell n}=\ell\mathbf R_1+n\mathbf R_2$, with the primitive
vectors of Eqs.~(S8) and (S17) for the square and triangular lattices,
respectively. The ribbon is periodic along $\mathbf R_1$ and contains
$N_y$ rows indexed by $n$. Fourier transforming along $\mathbf R_1$
gives the conserved momentum $k_1=\mathbf k\cdot\mathbf R_1=k_x$.

In both lattices, the retained bonds connect sites within a row or
between adjacent rows. With $q=\mathbf k\cdot\mathbf R_2$, we collect
the corresponding terms of the bulk Hamiltonian as
\begin{equation}
\mathcal H_s(\mathbf k)=B_s(k_1)+T_s(k_1)e^{iq}
                         +T_s^\dagger(k_1)e^{-iq}.
\end{equation}
For the square lattice, $q=k_y$, and Eq.~(S37) gives
\begin{align}
B_s^{\mathrm{sq}}&=-A_1\cos k_x\,\tau_z
  +s\left(\frac{\lambda}{2}-2J\cos k_x\right)\tau_y,\\
T_s^{\mathrm{sq}}&=\frac{A_1}{2}\tau_z-sJ\tau_y
  -iA_2\sin k_x\,\tau_x.
\end{align}
For the triangular lattice, the two bonds joining adjacent rows have
phases $q$ and $q-k_1$, since $\mathbf R_3=\mathbf R_2-\mathbf R_1$.
The row blocks are
\begin{align}
B_s^{\mathrm{tri}}&=-A\cos k_1\,\tau_z
  +s\left(\frac{\lambda}{2}-2J\cos k_1\right)\tau_y,\\
T_s^{\mathrm{tri}}&=\left(1+e^{-ik_1}\right)
  \left(\frac{A}{4}\tau_z-sJ\tau_y\right)
  +\frac{\sqrt{3}A}{4}\left(e^{-ik_1}-1\right)\tau_x.
\end{align}

For a transverse Bloch state, $\psi_{n+1}=e^{iq}\psi_n$, so $T_s$
is the block multiplying the orbital amplitudes on row $n+1$ in the
equation for row $n$. Restricting the row indices to
$1\leq n,n'\leq N_y$ gives the open-boundary
$2N_y\times 2N_y$ Hamiltonian
\begin{equation}
[\mathcal H_s^{\mathrm{rib}}(k_1)]_{nn'}
 =B_s\delta_{nn'}+T_s\delta_{n',n+1}
                 +T_s^\dagger\delta_{n',n-1}.
\end{equation}
We diagonalize this matrix at each $k_1$. For a normalized eigenstate
$\psi$, the edge weight is
$W_{\mathrm{edge}}=\sum_{n\in\mathcal E}\sum_{\mu=x,y}|\psi_{n\mu}|^2$,
where $\mathcal E$ contains the outer rows at both boundaries.
\bibliographystyle{apsrev4-2}
\bibliography{bibliography_final}